\documentclass[a4paper, 10pt, twocolumn]{article}
\usepackage[british]{babel}
\usepackage{microtype}
\usepackage{amsmath,amsfonts,amsthm}
\usepackage[svgnames,table]{xcolor}
\definecolor{GammaDarkGreen}{rgb}{0.113,0.278,0.2745}
\definecolor{GammaCharcoal}{rgb}{0.0706, 0.0706, 0.0706}
\definecolor{GammaRed}{HTML}{B71325}
\definecolor{GammaGreen}{HTML}{004846}
\usepackage{booktabs}
\usepackage{lastpage}
\usepackage{graphicx}
\usepackage{enumitem}
\setlist{leftmargin=*,itemsep=0.4ex,parsep=0ex,topsep=0.8ex,partopsep=0ex}
\setlist[itemize]{label=\color{GammaRed}$\triangleright$}
\usepackage{sectsty}
\chapterfont{\normalfont\Large\color{GammaRed}}
\sectionfont{\normalfont\Large\color{GammaRed}}
\subsectionfont{\normalfont\large\color{GammaCharcoal}}
\subsubsectionfont{\normalfont\normalsize\color{GammaGreen}}

\usepackage{subfig}

\usepackage{caption}
\DeclareCaptionLabelFormat{abbrevfig}{\color{GammaRed}Fig.\ #2}
\DeclareCaptionLabelFormat{abbrevtab}{\color{GammaRed}Tab.\ #2}
\usepackage[pdftex]{hyperref}
\pdftrailerid{}
\hypersetup{colorlinks=true,linkcolor=GammaDarkGreen,citecolor=GammaDarkGreen,filecolor=GammaDarkGreen,urlcolor=GammaDarkGreen}

\addto\extrasenglish{%
}

\usepackage{geometry}
\usepackage[utf8]{inputenc}
\usepackage[T1]{fontenc}
\IfFileExists{nimbusmononarrow.sty}{\usepackage{nimbusmononarrow}}{}
\usepackage{tgheros}
\usepackage{sansmath}
\usepackage{fancyhdr}
\usepackage{titling}

\newcommand{\authorstyle}[1]{{\large\color{GammaCharcoal}#1}}
\newcommand{\institution}[1]{{\footnotesize\itshape\color{GammaDarkGreen}#1\/}}
\newcommand{\onbehalf}[1]{{\large\color{GammaCharcoal}#1}}

\pretitle{%
    \noindent
    \begin{minipage}[t]{0.63\textwidth}\vspace{20pt}
        \LARGE\color{GammaRed}
}

\posttitle{%
    \end{minipage}%
    \hfill
    \begin{minipage}[t]{0.33\textwidth}\vspace{-50pt}
        \raggedleft
        \includegraphics[width=\linewidth]{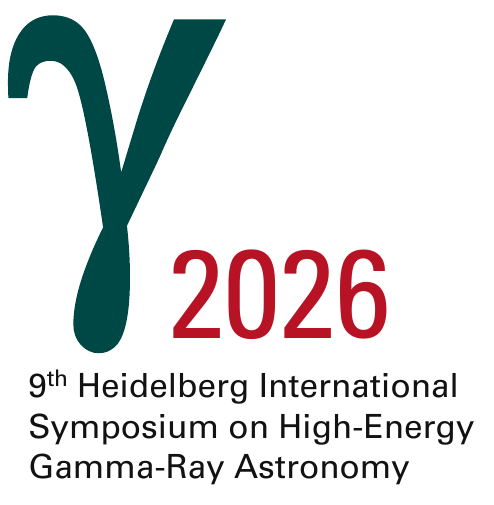}
    \end{minipage}%
}

\preauthor{\color{GammaDarkGreen}}
\postauthor{}
\predate{\begin{flushleft}\large\color{GammaRed}}
\postdate{\par\end{flushleft}}

\usepackage{lettrine}
\usepackage{xstring}
\newcommand{\initial}[1]{\lettrine[lines=2,findent=4pt,nindent=0pt]{\color{GammaRed}\emph{#1}}{}}

\usepackage[backend=bibtex,style=numeric-comp,sorting=none,giveninits=true,citestyle=numeric]{biblatex}
\usepackage[autostyle=true]{csquotes}

\usepackage{tikz}   

\AtEveryBibitem{\clearfield{number}\clearfield{month}}

\title{
    \raggedright\hyphenpenalty=10000
    Multi-wavelength view of 3C~279 during the 2017--2018 EHT campaigns, including an unprecedented $\gamma$-ray flare
}

\author{
    \authorstyle{E.~Aviano\textcolor{GammaDarkGreen}{\textsuperscript{1,2}}}
    \newline
    \onbehalf{on behalf of the EHT-MWL Science Working Group, and the EHT, \textit{Fermi}-LAT and MAGIC Collaborations}
    \newline\newline
    {\footnotesize
        \textsuperscript{\color{GammaDarkGreen}1}\institution{Dipartimento di Fisica, Universit\`a di Trieste, I-34127 Trieste, Italy}\\
        \textsuperscript{\color{GammaDarkGreen}2}\institution{Istituto Nazionale di Fisica Nucleare, Sezione di Trieste, I-34127 Trieste, Italy}\\
    }\\
}

\date{31st December 2026}
\newcommand{\website}{\href{https://plan.events.mpg.de/event/543/}{Proceedings of the 9th Heidelberg Gamma-Ray Symposium}}

\newcommand{\fermi}{\textit{Fermi}}
\newcommand{\swift}{\textit{Swift}}
\newcommand{\muas}{\ensuremath{\mu\mathrm{as}}}
\newcommand{\phflux}{\ensuremath{\mathrm{ph\,cm^{-2}\,s^{-1}}}}

\begin{document}
\sansmath\maketitle
\thispagestyle{fancy}

\initial{T}\emph{he flat-spectrum radio quasar 3C~279 was observed by the Event Horizon Telescope (EHT) at 230~GHz in 2017 April and 2018 April with an angular resolution of about 20~\muas, as part of quasi-simultaneous multi-wavelength (MWL) campaigns from radio to very-high-energy (VHE) $\gamma$ rays. In 2017 the EHT resolved a multi-component inner jet that changed on daily timescales, while the source showed a record UV--optical flare, strongly variable optical polarisation and enhanced GeV activity that faded during the EHT window, with a low X-ray state and no VHE detection. We describe the emission and its variability with the Turbulent Extreme Multi-Zone (TEMZ) model, in which turbulent plasma cells cross a standing conical shock in a partially helical magnetic field, and we discuss magnetic reconnection and a moving shock as alternative origins of the $\gamma$-ray activity. Preliminary 2018 results show an exceptionally bright $\gamma$-ray flare, which started about a week before the EHT observations and peaked shortly before them, without variability of comparable amplitude at lower frequencies.}

\section{Introduction}

Blazars are active galactic nuclei whose relativistic jets are closely aligned with our line of sight, so that Doppler boosting amplifies their non-thermal emission and compresses its variability timescales. The Flat-Spectrum Radio Quasar (FSRQ) 3C~279, at redshift $z=0.536$~\cite{Marziani1996}, is an archetype of the class. It was among the first sources in which Very-Long-Baseline Interferometry (VLBI) revealed rapid structural changes and apparent superluminal motion~\cite{Knight1971, Whitney1971}, and it is one of the brightest and most variable $\gamma$-ray quasars in the sky.

Long-term 43~GHz monitoring with the Very Long Baseline Array (VLBA) shows knots moving with apparent speeds of $\sim$10--37$c$, requiring bulk Lorentz factors up to $\sim$40~\cite{Larionov2020, Weaver2022}. A decade of MWL photometry and polarimetry (2008--2018) revealed strong variability, especially at high energies, interpreted with a predominantly helical magnetic field (or plasma moving along a spiral path) or with different Doppler boosting in stratified emission zones~\cite{Larionov2020}. \textit{RadioAstron} space-VLBI images at 22~GHz resolved the jet transversely into filaments, possibly threaded by a helical magnetic field, favouring differential Doppler boosting within the filaments over the shock-in-jet model as the origin of the radio variability~\cite{Fuentes2023}. At $\gamma$ rays, 3C~279 has produced some of the most extreme blazar outbursts seen by the \fermi\ Large Area Telescope (LAT), such as the giant flare of 2015 June~\cite{Ackermann2016} and the 2018 flares, whose minute-scale variability has been attributed to relativistic magnetic reconnection~\cite{Shukla2020}.

Thanks to its brightness and compactness at millimetre wavelengths, 3C~279 was the primary calibrator of the EHT observations of M87* and Sgr~A*~\cite{EHT2019, EHT2022}. The 2017 EHT data imaged its inner jet with a resolution of $\sim$20~\muas, i.e.\ $\sim$0.13~pc or $\sim$1700 Schwarzschild radii~\cite{Kim2020}. To place these images in a broadband context, extensive quasi-simultaneous MWL campaigns were coordinated by the EHT-MWL Science Working Group during the 2017 and 2018 EHT runs. In these proceedings we summarise the results of the 2017 campaign, recently published in~\cite{Principe2026} (see also~\cite{Principe2025}), and we present preliminary results from the 2018 campaign.

\section{The 2017 and 2018 EHT-MWL campaigns}

The EHT observed 3C~279 at 230~GHz on 2017 April 5, 6, 10 and 11, and on 2018 April 21 and 25. In both campaigns the MWL observations included the VLBA, the Korean VLBI Network (KVN), the Atacama Large Millimeter/submillimeter Array (ALMA) and the Submillimeter Array (SMA) in the radio and mm bands, the Perkins and Kanata (Japan) telescopes in the optical, \swift~\cite{Gehrels2004} in UV and X-rays, \fermi-LAT~\cite{Atwood2009} at GeV energies, and the Major Atmospheric Gamma Imaging Cherenkov (MAGIC) telescopes~\cite{Aleksic2016} at VHE. In 2017 the coverage was extended by the Global Millimetre VLBI Array (GMVA), and by the High Energy Stereoscopic System (H.E.S.S.)~\cite{Aharonian2006} at VHE~\cite{Principe2026}. Cumulative \textit{RadioAstron} observations (2016--2018) were also used. Because of the \fermi\ solar-array anomaly of 2018 March 16, LAT observations resumed only on 2018 April 8, about two weeks before the EHT run.

The \fermi-LAT data were analysed with a maximum-likelihood approach in a $15^\circ\times15^\circ$ region of interest, between 100~MeV and 1~TeV, starting from the 4FGL-DR4 catalogue~\cite{Ballet2023} and modelling 3C~279 with a log-parabola; light curves were computed in 3-hour bins. Details on the 2017 data sets are given in~\cite{Principe2026}.

\section{Results of the 2017 campaign}

\subsection{The inner jet at \texorpdfstring{20~\muas}{20 microarcseconds}}

\begin{figure}[t]
    \centering
    \includegraphics[width=\columnwidth]{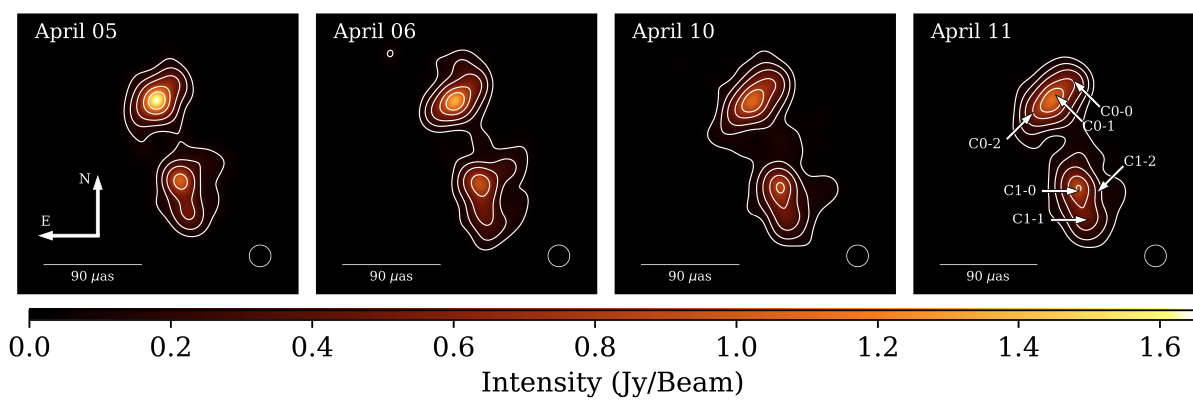}
    \caption{EHT images of 3C~279 at 230~GHz on 2017 April 5, 6, 10 and 11, with the jet components identified in the 2017 April 11 image. Reproduced from~\cite{Kim2020} under the CC BY 4.0 licence.}
    \label{fig:eht}
\end{figure}

The EHT images (\autoref{fig:eht}) show a multi-component structure on all four days~\cite{Kim2020}. The compact northern feature, elongated perpendicular to the jet direction seen at longer wavelengths, is identified with the core and contains the innermost component C0-0; the southern emission contains several moving sub-components. The morphology can be interpreted as a broad jet base, a bent jet or a knotty structure, and, for the first time, the jet components were seen to move over just a few days, with apparent speeds of $\sim$15$c$ and $\sim$20$c$~\cite{Kim2020}. Moreover, the flux density of the innermost core nearly doubled, from $\sim$0.5 to $\sim$0.95~Jy, between 2017 April 5--6 and 10--11~\cite{Principe2026}.

\subsection{Broadband variability}

\begin{figure}[t]
    \centering
    \includegraphics[width=\columnwidth]{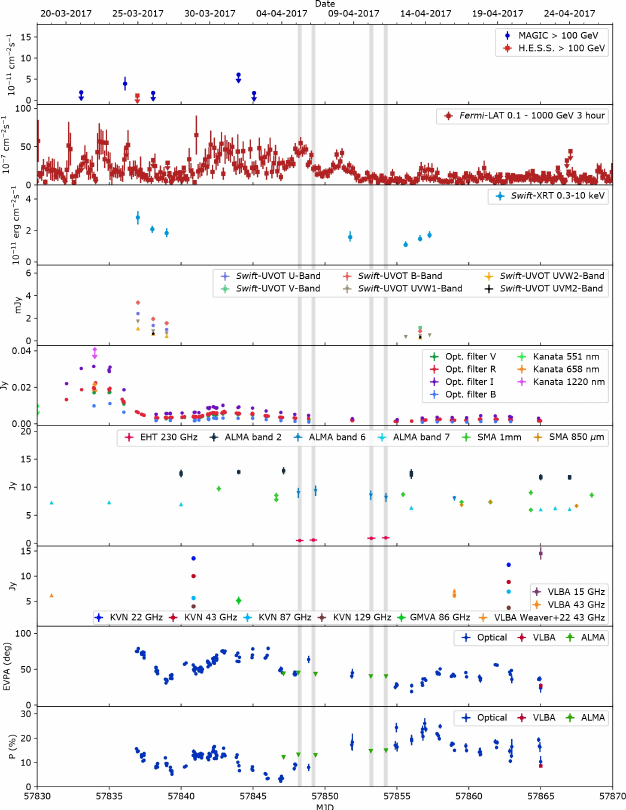}
    \caption{MWL light curves of 3C~279 between 2017 March 18 and April 26. From top to bottom: VHE (MAGIC and H.E.S.S.), \fermi-LAT (0.1--1000~GeV, 3-hour bins), \swift-XRT and \swift-UVOT, optical photometry, mm and cm flux densities (EHT, ALMA, SMA, KVN, GMVA, VLBA), optical and radio EVPA and polarisation degree. The grey bands mark the EHT observations. Adapted from~\cite{Principe2026}.}
    \label{fig:lc2017}
\end{figure}

The MWL light curves (\autoref{fig:lc2017}) reveal a very active source, whose variability is strongly energy dependent~\cite{Principe2026}:
\begin{itemize}
    \item in the UV--optical band 3C~279 reached a record flaring state, with the synchrotron flux rising by a factor of $\sim$20 above the historical low state and peaking on 2017 March 21--22, followed by a fading during the EHT campaign;
    \item the optical polarisation was highly variable, with the polarisation degree ranging from $\sim$5\% to $\sim$25\% and the electric-vector position angle (EVPA) varying between $\sim$20$^\circ$ and $\sim$80$^\circ$, following a similar temporal trend;
    \item at GeV energies \fermi-LAT recorded a series of flaring episodes. The average flux above 100~MeV was $(2.90\pm0.12)\times10^{-6}$~\phflux\ on 2017 April 5--6 and $(2.07\pm0.07)\times10^{-6}$~\phflux\ over 2017 April 5--11, declining to its long-term level by about 2017 April 9;
    \item in contrast, the X-ray state was low, with a 0.3--10~keV flux of $(1.5\pm0.3)\times10^{-11}$~erg\,cm$^{-2}$\,s$^{-1}$ and a hard photon index $\rm \Gamma_X=1.5\pm0.1$, and neither MAGIC nor H.E.S.S.\ detected significant VHE emission;
    \item at radio wavelengths, the flux density and polarisation of the VLBI core increased around mid-April, after the ejection of a new superluminal knot (C37) around 2017 April~2 ($\pm$13~days), moving with an apparent speed of $(25\pm2)c$~\cite{Principe2026, Weaver2022}.
\end{itemize}

\subsection{Quasi-simultaneous broadband spectrum}

\begin{figure}[t]
    \centering
    \includegraphics[width=\columnwidth]{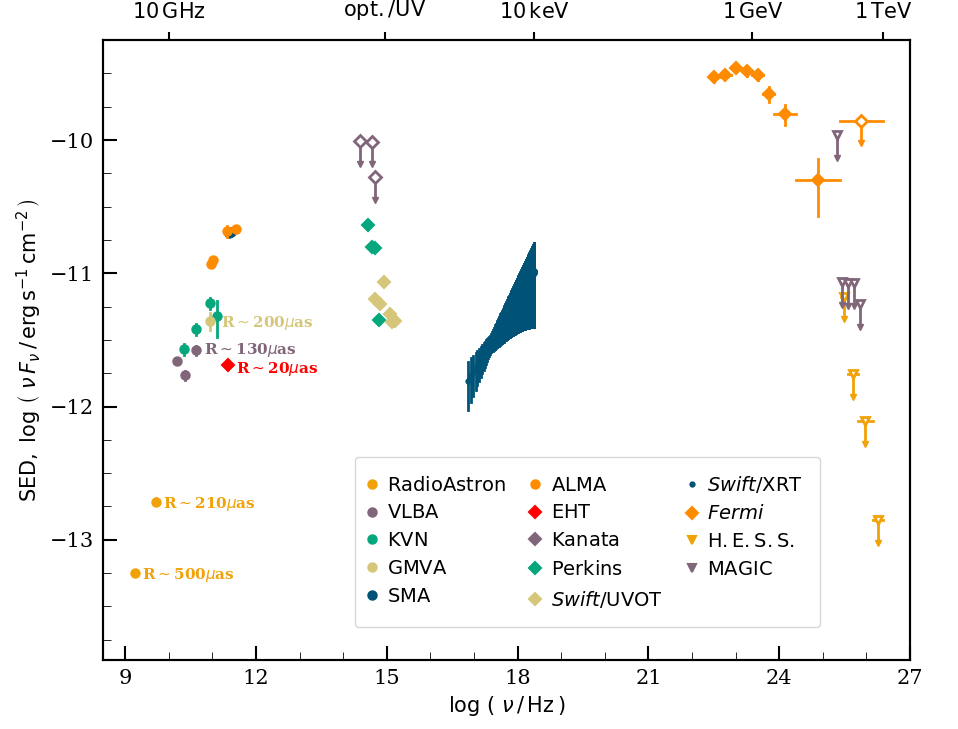}
    \caption{Quasi-simultaneous broadband SED of 3C~279 with 2017 April 10 as reference date for the EHT observations. Radio data are labelled with the angular scale ($R$) they probe. VHE upper limits are from MAGIC and H.E.S.S. Adapted from~\cite{Principe2026}.}
    \label{fig:sed2017}
\end{figure}

\autoref{fig:sed2017} shows the quasi-simultaneous spectral energy distribution (SED) built around 2017 April 10. It shows the two humps typical of FSRQs, with a dominant high-energy component peaking at 0.1--1~GeV, whose cutoff is constrained by the VHE upper limits. Since the radio instruments sample angular scales from $\sim$500~\muas\ down to the $\sim$20~\muas\ of the EHT, the modelling focuses on the measurements most directly associated with the innermost component C0-0.

\section{Modelling the 2017 emission}

\begin{figure}[t]
    \centering
    \includegraphics[width=\columnwidth]{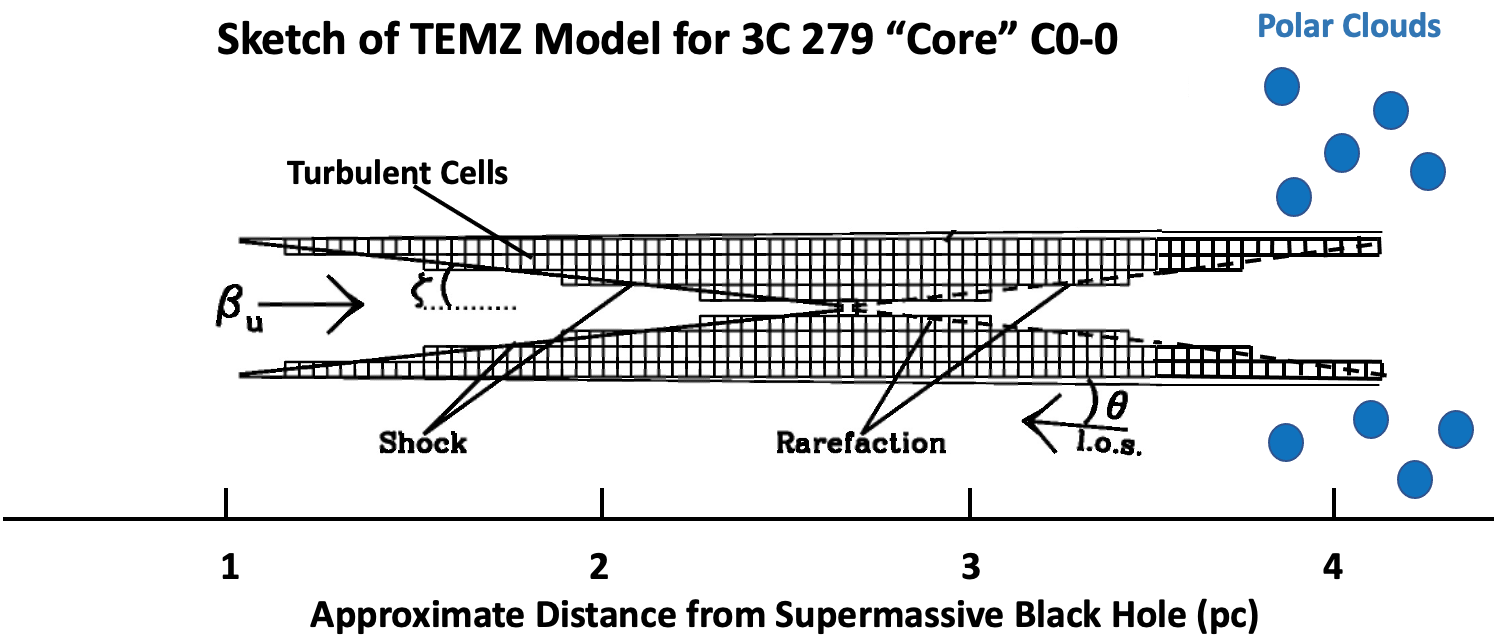}
    \caption{Sketch of the TEMZ model applied to the 3C~279 core C0-0: turbulent cells cross a standing conical shock and the subsequent rarefaction; seed photons for inverse-Compton scattering are provided by line-emitting polar clouds located $\sim$4~pc from the SMBH. Adapted from~\cite{Principe2026}.}
    \label{fig:temz_sketch}
\end{figure}

\begin{table*}[t]
    \centering
    \scriptsize
    \renewcommand{\arraystretch}{1.0}
    \begin{tabular}{@{}llp{0.73\textwidth}@{}}
        \multicolumn{3}{c}{\textbf{Parameters based on observations}} \\
        \toprule
        Parameter & Value & Description \\
        \midrule
        $v_\mathrm{lam}$ & $0.9997c$ & Bulk flow velocity of laminar component of the jet flow (Lorentz factor $=40.8$) \\
        $\theta$ & $1.5^\circ$ & Angle between jet axis and line of sight (set such that values of $v_\mathrm{lam}$ and $\theta$ result in apparent speed of $37c$ as reported for 2017 in~\cite{Larionov2020}) \\
        $v_\mathrm{turb}$ & $0.1c$ & 4-velocity of turbulent rotational component of the jet flow (see~\cite{Calafut2015}) \\
        $s$ & 2.4 & Slope of electron power-law energy distribution immediately past the shock front \\
        $\ell$ & 0.04~pc & Transverse diameter of a cell \\
        $\Delta z$ & 0.048~pc & Length of a cell \\
        $\phi$ & $0.9^\circ$ & Intrinsic opening half-angle of jet~\cite{Weaver2022} \\
        --- & $7\times10^{43}$~erg\,s$^{-1}$ & Luminosity of thermal emission from polar clouds \\
        --- & 4~pc & Mean distance of polar clouds from SMBH \\
        --- & 0.3~pc & Mean distance of polar clouds from jet axis \\
        \midrule
        \multicolumn{3}{c}{\textbf{Parameters based on modelling}} \\
        \midrule
        Parameter & Value & Description \\
        \midrule
        $\sigma_B$, $\sigma_n$ & 0.3 & Dispersion-to-mean ratio of turbulent fluctuations in magnetic energy and electron densities \\
        $\xi$ & 1.2 & Parameter in the exponent of the modulation of the input energy \\
        $\langle B\rangle$ & 0.03~G & Mean value of magnetic field immediately upstream of shock \\
        $u_e/u_B$ & 8 & Mean ratio of relativistic electron to magnetic energy densities immediately upstream of shock \\
        $N_\mathrm{cells}$ & 2880 & Total number of computational cells \\
        $E_\mathrm{max,max}$ & $2\times10^5\,m_ec^2$ & Highest value of maximum electron energy after plasma crosses shock \\
        $E_\mathrm{max,min}$ & $1\times10^4\,m_ec^2$ & Lowest value of maximum electron energy after plasma crosses shock \\
        $E_\mathrm{min}$ & $800\,m_ec^2$ & Minimum electron energy after plasma crosses shock \\
        $\langle B_\mathrm{ord}/B_\mathrm{tot}\rangle$ & 0.7 & Mean ratio of ordered helical to total (helical+turbulent) magnetic field \\
        $\psi$ & $70^\circ$ & Pitch angle of helical magnetic field \\
        \bottomrule
    \end{tabular}
    \caption{Parameters of the TEMZ model for 3C~279~\cite{Principe2026}.}
    \label{tab:temz}
\end{table*}

To describe not only the SED but also the variability of flux, polarisation degree and EVPA, we adopted the Turbulent Extreme Multi-Zone (TEMZ) model~\cite{Marscher2014}. In TEMZ, the relativistic plasma is divided into many turbulent cells, each with its own magnetic field orientation and particle content, which cross a standing conical shock (\autoref{fig:temz_sketch}). Compression and particle acceleration at the shock produce flares, while the cell-to-cell differences generate stochastic fluctuations of flux and polarisation. The model is phenomenological: it aims at reproducing the statistical behaviour of the source rather than the exact sequence of individual flares.

For 3C~279, the innermost EHT component C0-0 is interpreted as the standing shock, located $\sim$1~pc from the supermassive black hole (SMBH)~\cite{Principe2026}. The simulation uses 2880 cells with a transverse diameter of 0.04~pc, a jet width consistent with the observed one, and a magnetic field that is 70\% ordered (helical) and 30\% turbulent. Synchrotron radiation accounts for the radio-to-optical emission and synchrotron self-Compton contributes mainly in X-rays, while the $\gamma$ rays are dominated by external-Compton scattering of line photons from polar clouds located $\sim$4~pc from the SMBH, i.e.\ outside the broad-line region. The parameters are listed in \autoref{tab:temz}.

\begin{figure*}[t]
    \centering
    \subfloat[]{\includegraphics[height=5.8cm]{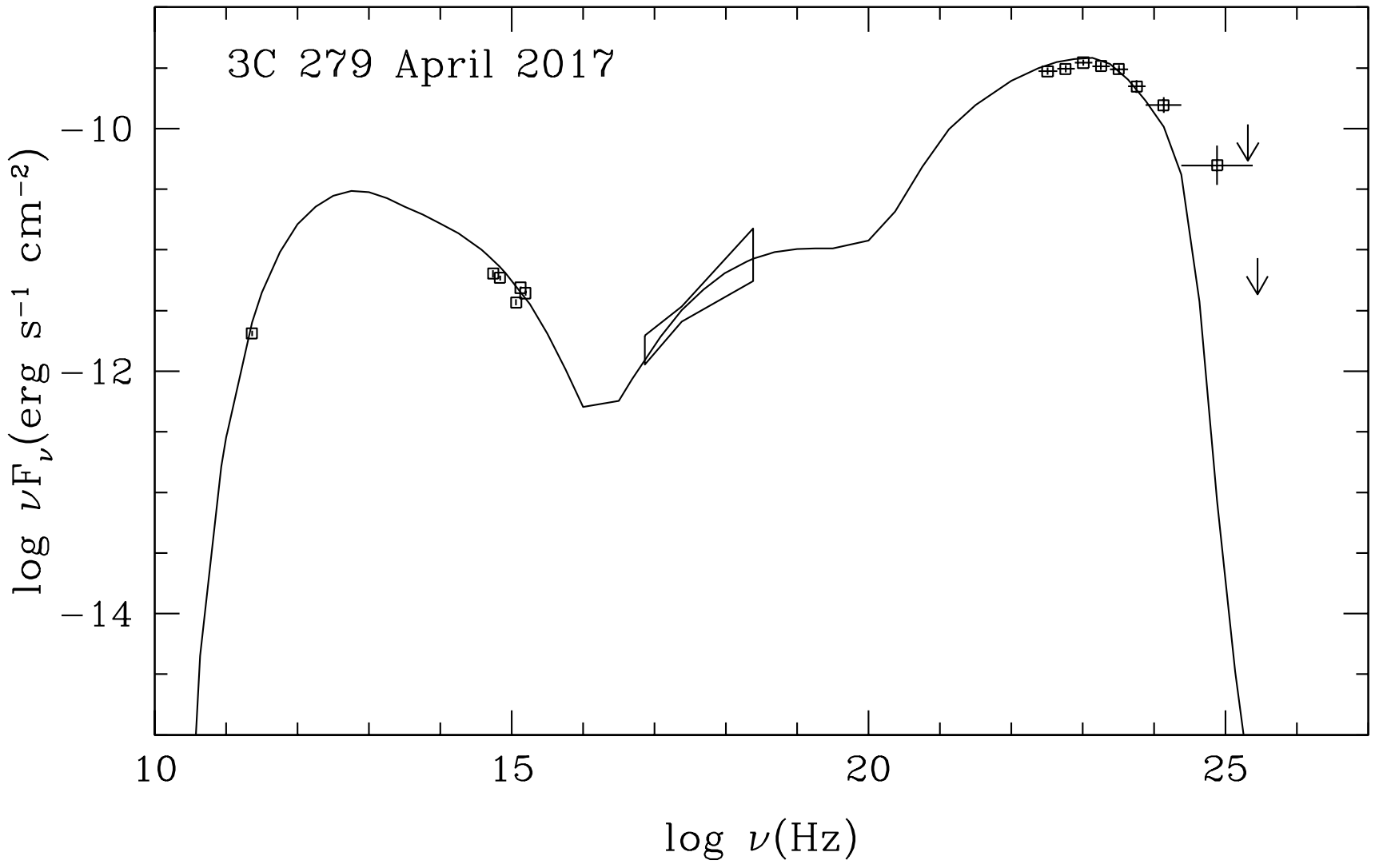}\label{fig:temz_sed}}
    \hspace{0.6cm}
    \subfloat[]{\includegraphics[height=5.8cm]{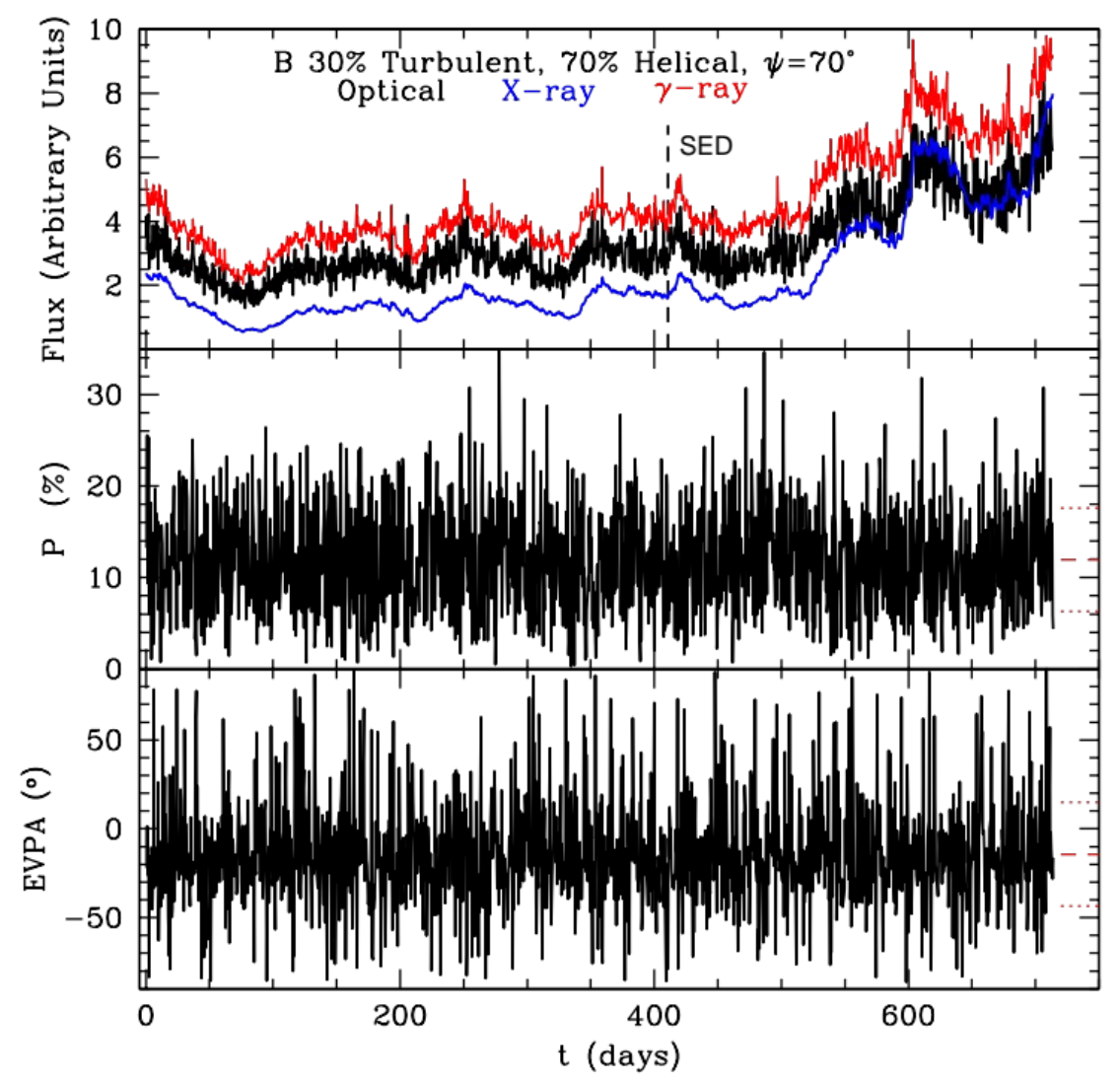}\label{fig:temz_lc}}
    \caption{TEMZ results for the 3C~279 core C0-0. (a) Simulated SED (solid line) at the epoch at which the simulation best reproduces the observed MWL data of 2017 April (symbols; arrows are upper limits). (b) Simulated optical (black), X-ray (blue) and $\gamma$-ray (red) light curves, polarisation degree and EVPA for a magnetic field that is 30\% turbulent and 70\% helical ($\psi=70^\circ$); the dashed line marks the epoch of the SED in panel (a). Adapted from~\cite{Principe2026}.}
    \label{fig:temz}
\end{figure*}

\autoref{fig:temz} shows the representative simulated SED of C0-0, selected at the epoch at which the simulation best matches the observed data, together with the simulated light curves. With a mean magnetic field upstream of the shock of $\sim$0.03~G, an electron-to-magnetic energy density ratio $u_e/u_B\simeq8$, i.e.\ a particle-dominated plasma far from equipartition, and a helical-field pitch angle of $\sim$70$^\circ$, the simulation approximately reproduces the observed order-of-magnitude range of the fluxes and yields a mean optical polarisation degree close to the measured one ($14\pm5\%$~\cite{Principe2026}). This solution is not unique, and the gaps in the observational sampling prevent a one-to-one comparison between simulated and observed light curves: the model demonstrates plausibility, not uniqueness.

\subsection{Origin of the \texorpdfstring{$\gamma$}{gamma}-ray activity}

At least three scenarios can account for the high-energy activity observed in 2017~\cite{Principe2026}.
\begin{enumerate}[label=\color{GammaRed}\arabic*.]
    \item \textit{Turbulent cells crossing a standing shock.} In the TEMZ picture, cells passing through the stationary conical shock are compressed, which can trigger rapid $\gamma$-ray flares.
    \item \textit{Magnetic reconnection.} Kink or shear-flow instabilities in a turbulent plasma can create filamentary current structures that trigger fast relativistic reconnection and intense high-energy emission, as proposed for the 2018 flares of 3C~279~\cite{Shukla2020}.
    \item \textit{A moving shock or knot.} The ejection of the superluminal knot C37 around 2017 April~2 ($\pm$13 days), followed by a pronounced increase of the total and polarised radio-core emission in 2017 April--May~\cite{Principe2026, Weaver2022}, makes this scenario attractive, although the timing uncertainty prevents a firm association.
\end{enumerate}
None of these mechanisms can be uniquely singled out with the available data. However, the EHT structure, the polarisation and the broadband variability are all consistent with a dynamic, magnetically structured and turbulent inner jet.

\section{The 2018 campaign: preliminary results}

\begin{figure}[t]
    \centering
    \begin{tikzpicture}
        \node[anchor=south west, inner sep=0] (img) at (0,0) {\includegraphics[width=\columnwidth]{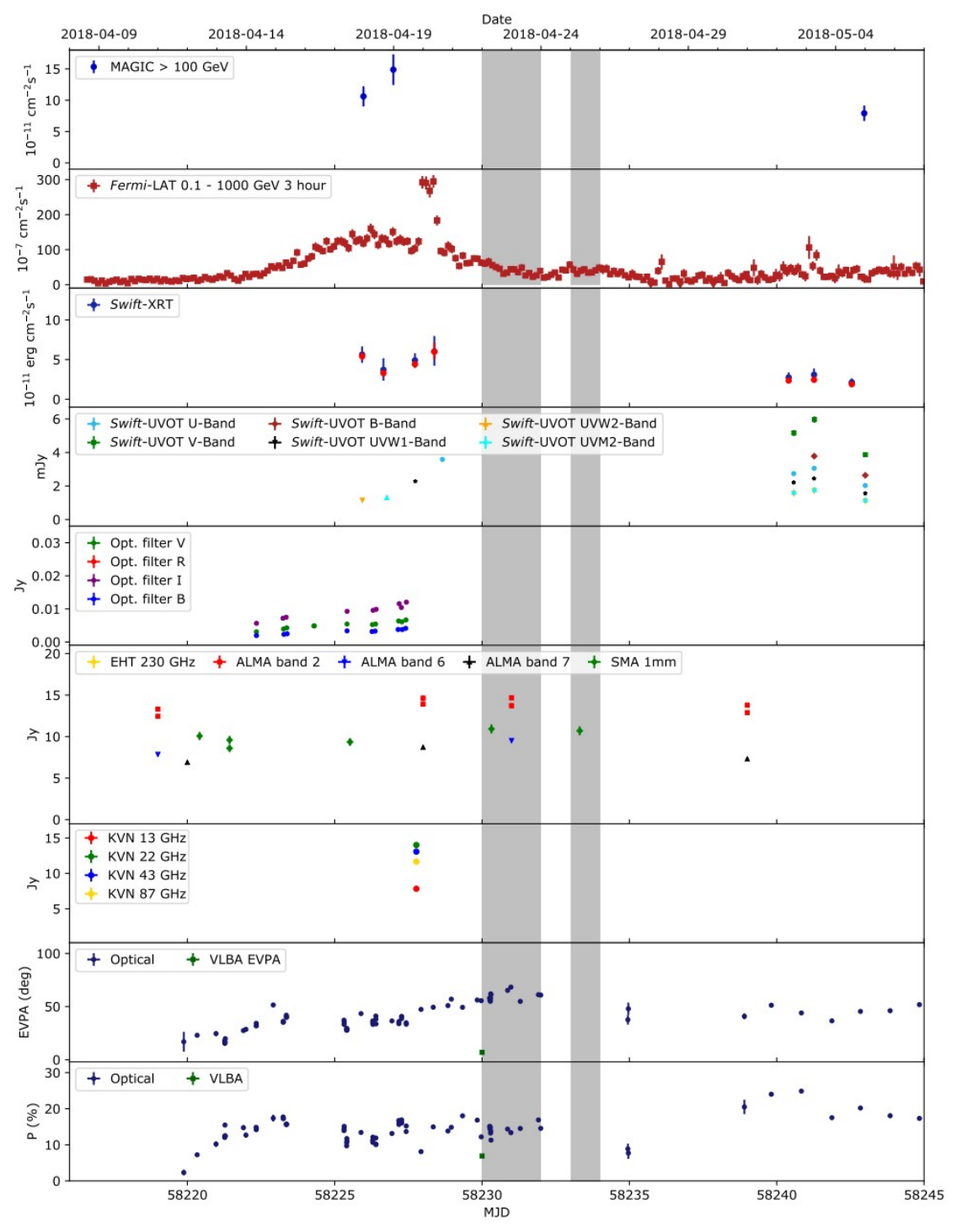}};
        \begin{scope}[x={(img.south east)}, y={(img.north west)}]
            \node[rotate=30, text=GammaRed, opacity=0.55, font=\sffamily\bfseries\LARGE] at (0.55, 0.45) {PRELIMINARY};
        \end{scope}
    \end{tikzpicture}
    \caption{\textbf{Preliminary} MWL light curves of 3C~279 between 2018 April 8 and May 6. From top to bottom: MAGIC ($>$100~GeV), \fermi-LAT (0.1--1000~GeV, 3-hour bins), \swift-XRT (blue and red points: two independent analyses of the same observations), \swift-UVOT, optical photometry, mm and cm flux densities (EHT, ALMA, SMA, KVN), optical and VLBA EVPA and polarisation degree. The grey bands indicate the EHT run only approximately: the observations took place on 2018 April 21 and 25.}
    \label{fig:lc2018}
\end{figure}

The preliminary 2018 light curves are shown in \autoref{fig:lc2018}. Around the 2018 EHT run, 3C~279 underwent an exceptionally bright $\gamma$-ray flaring episode. The flux started to rise around 2018 April 14, about a week before the EHT observations, and the daily flux above 100~MeV reached $\sim$$10^{-5}$~\phflux\ on 2018 April 16~\cite{ATel11542}. The 3-hour \fermi-LAT flux then peaked at $\sim$$3\times10^{-5}$~\phflux\ on 2018 April 20, shortly before the start of the EHT observations, and quickly decayed. Within this flare, orbit-binned fluxes of $(3.4\pm0.2)\times10^{-5}$~\phflux\ and flux-doubling times of minutes were reported~\cite{Shukla2020}, placing it among the brightest $\gamma$-ray events ever recorded from the source. Although comparable to the giant outburst of 2015 June~\cite{Ackermann2016}, a flare of this brightness is unprecedented in the EHT-MWL campaigns on 3C~279: its 3-hour peak is about ten times the average flux measured on 2017 April 5--6. VHE emission was also detected by MAGIC during the rising phase of the flare~\cite{ATel11545}.

In the preliminary data, no variability of comparable amplitude is seen at the other sampled frequencies during this interval. This contrast with 2017 raises the question of whether the 2018 high-energy activity was produced in a region, or through a mechanism, that did not generate a strong lower-energy counterpart. The analysis of the 2018 EHT data, the assembly of the MWL data set and the modelling are still ongoing, and a physical interpretation will be presented in a forthcoming publication.

\section{Summary and outlook}

The first two EHT campaigns on 3C~279 (2017 April 5--11 and 2018 April 21--25) were accompanied by broad MWL observations from radio to VHE $\gamma$ rays. In 2017 the EHT resolved a complex inner jet, changing on daily timescales, while the broadband activity was highly non-uniform: a record UV--optical state and enhanced GeV activity came with large polarisation changes, a low X-ray state and no VHE detection. The TEMZ model, with turbulent cells crossing a standing shock in a partially helical magnetic field, provides a plausible description of these data, while magnetic reconnection and a moving shock remain viable alternatives for the $\gamma$-ray activity. The 2018 campaign caught an exceptionally bright $\gamma$-ray flare just before the EHT observations, with no comparable variability at lower frequencies in the preliminary data; these results, including the EHT images and the modelling, will be presented in a forthcoming paper. Together, the two campaigns show that simultaneous imaging, timing, spectroscopy and polarimetry are essential to locate the high-energy emission zone in blazar jets.

\section*{Acknowledgements}
\footnotesize
We thank all the members of the EHT-MWL Science Working Group and of the EHT, \fermi-LAT and MAGIC Collaborations who contributed to these campaigns; full acknowledgements are given in~\cite{Principe2026}.
The \fermi\ LAT Collaboration acknowledges generous ongoing support from a number of agencies and institutes that have supported both the development and the operation of the LAT as well as scientific data analysis. These include the National Aeronautics and Space Administration and the Department of Energy in the United States, the Commissariat \`a l'Energie Atomique and the Centre National de la Recherche Scientifique / Institut National de Physique Nucl\'eaire et de Physique des Particules in France, the Agenzia Spaziale Italiana and the Istituto Nazionale di Fisica Nucleare in Italy, the Ministry of Education, Culture, Sports, Science and Technology (MEXT), High Energy Accelerator Research Organization (KEK) and Japan Aerospace Exploration Agency (JAXA) in Japan, and the K.~A.~Wallenberg Foundation, the Swedish Research Council and the Swedish National Space Board in Sweden. Additional support for science analysis during the operations phase is gratefully acknowledged from the Istituto Nazionale di Astrofisica in Italy and the Centre National d'\'Etudes Spatiales in France. This work performed in part under DOE Contract DE-AC02-76SF00515.
E.A. acknowledges ISCRA for awarding this project access to the LEONARDO supercomputer, owned by the EuroHPC Joint Undertaking, hosted by CINECA (Italy).
\normalsize

\printbibliography[title={References}]

@article{Principe2026,
    author  = {{Principe}, G. and {Algaba}, J.~C. and {Aviano}, E. and {Cheong}, W.~Y. and {Hada}, K. and {Haggard}, D. and {Hahn}, A. and {Jorstad}, S.~G. and {Kravchenko}, E.~V. and {Kovalev}, Y. and others},
    title   = {{Broadband multiwavelength properties of the archetypal blazar 3C 279 during the 2017 Event Horizon Telescope campaign}},
    journal = {Astronomy \& Astrophysics},
    volume  = {712},
    pages   = {A224},
    year    = {2026},
    doi     = {10.1051/0004-6361/202659551},
    eprint  = {2606.25868},
    archivePrefix = {arXiv}
}

@inproceedings{Principe2025,
    author    = {{Principe}, G. and {for the EHT-MWL Science Working Group} and {the EHT, Fermi-LAT, H.E.S.S., MAGIC and VERITAS Collaborations}},
    title     = {{Multi-wavelength view of 3C 279 during the 2017 EHT campaign}},
    booktitle = {Proceedings of the 39th International Cosmic Ray Conference (ICRC2025)},
    series    = {PoS},
    volume    = {501},
    pages     = {814},
    year      = {2025},
    doi       = {10.22323/1.501.0814}
}

@article{Kim2020,
    author  = {{Kim}, J.-Y. and {Krichbaum}, T.~P. and {Broderick}, A.~E. and {Wielgus}, M. and {Blackburn}, L. and {G{\'o}mez}, J.~L. and {Johnson}, M.~D. and {Bouman}, K.~L. and {Chael}, A. and {Akiyama}, K. and others},
    title   = {{Event Horizon Telescope imaging of the archetypal blazar 3C 279 at an extreme 20 microarcsecond resolution}},
    journal = {Astronomy \& Astrophysics},
    volume  = {640},
    pages   = {A69},
    year    = {2020},
    doi     = {10.1051/0004-6361/202037493}
}

@article{Larionov2020,
    author  = {{Larionov}, V.~M. and {Jorstad}, S.~G. and {Marscher}, A.~P. and {Villata}, M. and {Raiteri}, C.~M. and {Smith}, P.~S. and {Agudo}, I. and others},
    title   = {{Multiwavelength behaviour of the blazar 3C 279: decade-long study from $\gamma$-ray to radio}},
    journal = {Monthly Notices of the Royal Astronomical Society},
    volume  = {492},
    number  = {3},
    pages   = {3829--3848},
    year    = {2020},
    doi     = {10.1093/mnras/staa082}
}

@article{Fuentes2023,
    author  = {{Fuentes}, A. and {G{\'o}mez}, J.~L. and {Mart{\'\i}}, J.~M. and {Perucho}, M. and {Zhao}, G.-Y. and {Lico}, R. and others},
    title   = {{Filamentary structures as the origin of blazar jet radio variability}},
    journal = {Nature Astronomy},
    volume  = {7},
    pages   = {1359--1367},
    year    = {2023},
    doi     = {10.1038/s41550-023-02105-7}
}

@article{Marscher2014,
    author  = {{Marscher}, A.~P.},
    title   = {{Turbulent, Extreme Multi-zone Model for Simulating Flux and Polarization Variability in Blazars}},
    journal = {The Astrophysical Journal},
    volume  = {780},
    pages   = {87},
    year    = {2014},
    doi     = {10.1088/0004-637X/780/1/87}
}

@article{Shukla2020,
    author  = {{Shukla}, A. and {Mannheim}, K.},
    title   = {{Gamma-ray flares from relativistic magnetic reconnection in the jet of the quasar 3C 279}},
    journal = {Nature Communications},
    volume  = {11},
    pages   = {4176},
    year    = {2020},
    doi     = {10.1038/s41467-020-17912-z}
}

@article{Knight1971,
    author  = {{Knight}, C.~A. and {Robertson}, D.~S. and {Rogers}, A.~E.~E. and {Shapiro}, I.~I. and {Whitney}, A.~R. and others},
    title   = {{Quasars: Millisecond-of-Arc Structure Revealed by Very-Long-Baseline Interferometry}},
    journal = {Science},
    volume  = {172},
    pages   = {52--54},
    year    = {1971},
    doi     = {10.1126/science.172.3978.52}
}

@article{Whitney1971,
    author  = {{Whitney}, A.~R. and {Shapiro}, I.~I. and {Rogers}, A.~E.~E. and {Robertson}, D.~S. and {Knight}, C.~A. and {Clark}, T.~A. and {Goldstein}, R.~M. and {Marandino}, G.~E. and {Vandenberg}, N.~R.},
    title   = {{Quasars Revisited: Rapid Time Variations Observed Via Very-Long-Baseline Interferometry}},
    journal = {Science},
    volume  = {173},
    pages   = {225--230},
    year    = {1971},
    doi     = {10.1126/science.173.3993.225}
}

@article{Marziani1996,
    author  = {{Marziani}, P. and {Sulentic}, J.~W. and {Dultzin-Hacyan}, D. and {Calvani}, M. and {Moles}, M.},
    title   = {{Comparative Analysis of the High- and Low-Ionization Lines in the Broad-Line Region of Active Galactic Nuclei}},
    journal = {The Astrophysical Journal Supplement Series},
    volume  = {104},
    pages   = {37},
    year    = {1996},
    doi     = {10.1086/192291}
}

@article{EHT2019,
    author  = {{Event Horizon Telescope Collaboration}},
    title   = {{First M87 Event Horizon Telescope Results. I. The Shadow of the Supermassive Black Hole}},
    journal = {The Astrophysical Journal Letters},
    volume  = {875},
    pages   = {L1},
    year    = {2019},
    doi     = {10.3847/2041-8213/ab0ec7}
}

@article{EHT2022,
    author  = {{Event Horizon Telescope Collaboration}},
    title   = {{First Sagittarius A* Event Horizon Telescope Results. I. The Shadow of the Supermassive Black Hole in the Center of the Milky Way}},
    journal = {The Astrophysical Journal Letters},
    volume  = {930},
    pages   = {L12},
    year    = {2022},
    doi     = {10.3847/2041-8213/ac6674}
}

@article{Weaver2022,
    author  = {{Weaver}, Z.~R. and {Jorstad}, S.~G. and {Marscher}, A.~P. and others},
    title   = {{Kinematics of Parsec-scale Jets of Gamma-Ray Blazars at 43 GHz during 10 yr of the VLBA-BU-BLAZAR Program}},
    journal = {The Astrophysical Journal Supplement Series},
    volume  = {260},
    pages   = {12},
    year    = {2022},
    doi     = {10.3847/1538-4365/ac589c}
}

@article{Calafut2015,
    author  = {{Calafut}, V. and {Wiita}, P.~J.},
    title   = {{Modeling the Emission from Turbulent Relativistic Jets in Active Galactic Nuclei}},
    journal = {Journal of Astrophysics and Astronomy},
    volume  = {36},
    pages   = {255--268},
    year    = {2015},
    doi     = {10.1007/s12036-015-9324-2}
}

@article{Ackermann2016,
    author  = {{Ackermann}, M. and others},
    title   = {{Minute-timescale >100 MeV $\gamma$-Ray Variability during the Giant Outburst of Quasar 3C 279 Observed by Fermi-LAT in 2015 June}},
    journal = {The Astrophysical Journal Letters},
    volume  = {824},
    pages   = {L20},
    year    = {2016},
    doi     = {10.3847/2041-8205/824/2/L20}
}

@article{Atwood2009,
    author  = {{Atwood}, W.~B. and others},
    title   = {{The Large Area Telescope on the Fermi Gamma-Ray Space Telescope Mission}},
    journal = {The Astrophysical Journal},
    volume  = {697},
    pages   = {1071--1102},
    year    = {2009},
    doi     = {10.1088/0004-637X/697/2/1071}
}

@article{Ballet2023,
    author  = {{Ballet}, J. and {Bruel}, P. and {Burnett}, T.~H. and {Lott}, B. and {The Fermi-LAT Collaboration}},
    title   = {{Fermi Large Area Telescope Fourth Source Catalog Data Release 4 (4FGL-DR4)}},
    journal = {arXiv e-prints},
    pages   = {arXiv:2307.12546},
    year    = {2023},
    eprint  = {2307.12546},
    archivePrefix = {arXiv}
}

@article{Aleksic2016,
    author  = {{Aleksi{\'c}}, J. and others},
    title   = {{The major upgrade of the MAGIC telescopes, Part II: A performance study using observations of the Crab Nebula}},
    journal = {Astroparticle Physics},
    volume  = {72},
    pages   = {76--94},
    year    = {2016},
    doi     = {10.1016/j.astropartphys.2015.02.005}
}

@article{Aharonian2006,
    author  = {{Aharonian}, F. and others},
    title   = {{Observations of the Crab nebula with HESS}},
    journal = {Astronomy \& Astrophysics},
    volume  = {457},
    pages   = {899--915},
    year    = {2006},
    doi     = {10.1051/0004-6361:20065351}
}

@article{Gehrels2004,
    author  = {{Gehrels}, N. and others},
    title   = {{The Swift Gamma-Ray Burst Mission}},
    journal = {The Astrophysical Journal},
    volume  = {611},
    pages   = {1005--1020},
    year    = {2004},
    doi     = {10.1086/422091}
}

@misc{ATel11542,
    author       = {{Ojha}, R. and {van Zyl}, P.},
    title        = {{Fermi LAT detection of renewed strong GeV activity from the FSRQ 3C 279}},
    howpublished = {The Astronomer's Telegram, No. 11542},
    year         = {2018}
}

@misc{ATel11545,
    author       = {{Mirzoyan}, R.},
    title        = {{MAGIC detection of increased activity from FSRQ 3C 279 at very-high-energy gamma rays}},
    howpublished = {The Astronomer's Telegram, No. 11545},
    year         = {2018}
}

\end{document}